\documentclass{aastex701}
\usepackage{booktabs}

\shorttitle{Auroral Radio Emission Model}
\shortauthors{Satyagraha et al.}

\begin{document}

\title{A Simplified Analytical Model for Auroral Radio Emission in Gas Giants and Ultracool Dwarfs}

\author[orcid=0009-0008-9155-7002,gname=Asa,sname=Satyagraha]{Asa Satyagraha}
\affiliation{Department of Physics, Faculty of Science, Tokyo University of Science, 1-3 Kagurazaka, Shinjuku, Tokyo 162-8601, Japan}
\email[show]{greggyasa@gmail.com}

\author[orcid=0000-0002-0636-4687,gname=Tomoki,sname=Kimura]{Tomoki Kimura}
\affiliation{Department of Physics, Faculty of Science, Tokyo University of Science, 1-3 Kagurazaka, Shinjuku, Tokyo 162-8601, Japan}
\email[show]{kimura@rs.tus.ac.jp}

\author[orcid=0000-0002-2786-0786,gname=Yuka,sname=Fujii]{Yuka Fujii}
\affiliation{Division of Science, National Astronomical Observatory of Japan, 2-21-1 Osawa, Mitaka, Tokyo 181-8588, Japan}
\affiliation{Graduate Institute for Advanced Studies, SOKENDAI, 2-21-1 Osawa, Mitaka, Tokyo 181-8588, Japan}
\affiliation{Department of Earth and Planetary Science, University of Tokyo, 7-3-1 Hongo, Bunkyo-ku, Tokyo 113-0033, Japan}
\email{yuka.fujii@nao.ac.jp}

\author[orcid=0000-0001-8817-0589,gname=Chihiro,sname=Tao]{Chihiro Tao}
\affiliation{National Institute of Information and Communications Technology (NICT), Koganei, Tokyo 184-8795, Japan}
\email{chihiro.tao@nict.go.jp}

\author[orcid=0009-0005-2773-165X, gname=Ryota,sname=Hara]{Ryota Hara}
\affiliation{Department of Physics, Faculty of Science, Tokyo University of Science, 1-3 Kagurazaka, Shinjuku, Tokyo 162-8601, Japan}
\email{1225557@ed.tus.ac.jp}

\author[gname=Kosei,sname=Myoga]{Kosei Myoga}
\affiliation{Department of Physics, Faculty of Science, Tokyo University of Science, 1-3 Kagurazaka, Shinjuku, Tokyo 162-8601, Japan}
\email{1226563@ed.tus.ac.jp}

\author[orcid=0000-0002-8004-6409,gname=Jonathan,sname=Nichols]{Jonathan D. Nichols}
\affiliation{Department of Physics and Astronomy, University of Leicester, Leicester, LE1 7RH, UK}
\email{jdn4@leicester.ac.uk}

\author[orcid=0000-0001-9948-5316,gname=Hajime,sname=Kita]{Hajime Kita}
\affiliation{Department of Information and Communication Engineering, Tohoku Institute of Technology, Sendai 982-8577, Japan}
\email{hajimekita@tohtech.ac.jp}

\begin{abstract}

Auroral radio emission offers a direct probe of a planet's magnetic field. At the solar system gas giants, it is powered by rotationally driven magnetosphere--ionosphere coupling, a process now also proposed for the radio signals detected from ultracool dwarfs and hot Jupiters, their extrasolar gaseous analogs. Interpreting these signals, however, has required coupling models whose key inputs, the magnetic flux function and the plasma mass-loading rate, cannot be measured for such objects, and are tied to specific, well-studied planets. We developed a revised, simplified analytical model that uses an empirical plasma-velocity profile to reduce the radio power to a few observable parameters. Calibrated against Jupiter and Saturn, it reproduces their auroral current structure and total dissipated power to within a factor of three of previous estimates, fixing a Joule-dissipation-to-radio conversion factor of $\sim10^{-4}$. Applied to three observed radio-emitting ultracool dwarfs, it reproduces their observed radio powers ($\sim10^{15}$--$10^{16}$ W) for plausible ranges of magnetospheric size and Pedersen conductance (up to $\sim$100 mho), sustained by auroral ionization of their cool atmospheres. For the exoplanet case, the model is consistent with the tentative LOFAR detection of the hot Jupiter $\tau$ Boo b with a magnetosphere compressed to a few planetary radii and a stellar-wind pressure matching independent magnetohydrodynamic wind models. A single shear-based framework is thus applicable across gas giants, ultracool dwarfs, and a hot Jupiter, and can predict the auroral radio power of candidate targets to guide searches with next-generation low-frequency facilities.
\end{abstract}



\section{Introduction} \label{sec:intro}

More than 6000 exoplanets have now been detected and characterized through radial velocity \citep{1995Natur.378..355M}, transit \citep{2000ApJ...529L..45C}, and astrometric techniques \citep[see][for a comprehensive review of detection methods]{2018exha.book.....P}, yet their magnetic fields remain directly unmeasured. The magnetic fields are crucial to understanding planetary interior structure and dynamo activity, mediate star-planet interactions, and contribute to the sustained habitability of planets through atmospheric retention and protection from stellar energetic charged particles \citep{2005AsBio...5..587G,2009A&ARv..17..181L,2014MNRAS.444.3761O,2019AREPS..47...67O,2020JGRA..12527639G}.

Auroral radio emissions offer a promising observational pathway towards the detection of exoplanetary magnetic fields \citep{1999JGR...10414025F,2001Ap&SS.277..293Z,2007P&SS...55..598Z}. These emissions are generated primarily through the Cyclotron Maser Instability \citep[CMI;][]{1979ApJ...230..621W,1998JGR...10320159Z,2006A&ARv..13..229T}, which operates efficiently in the polar regions where the local electron cyclotron frequency $f_{\mathrm{ce}}$ exceeds the plasma frequency $f_{\mathrm{pe}}$, a condition satisfied in the low-density, strongly magnetized auroral zones of planetary magnetospheres \citep{1982ApJ...259..844M}. CMI is emitted at the local electron cyclotron frequency in the source region ($f_{\mathrm{ce}}\,[\mathrm{MHz}] \approx 2.8\,B\,[\mathrm{G}]$; \citealt{1999JGR...10414025F}), and the maximum detectable frequency corresponds to the magnetic flux density at the lowest altitude of the source region, which is approximately the planetary surface magnetic field. This offers a model-independent measurement of the planetary magnetic field that requires no complex assumptions and, unlike indirect diagnostics such as chromospheric emission from star--planet interaction \citep{2018AJ....156..262C} or early-ingress (bow-shock) signatures in near-ultraviolet transits \citep{2010ApJ...722L.168V}, both of which can also arise from intrinsic stellar activity or non-magnetic processes, is not subject to false positives \citep{2015ASSL..411..213G}. CMI emission is also nearly 100\% circularly polarized and strongly beamed, with the beaming geometry producing periodic bursts whose repetition period traces the planetary rotation or orbital motion \citep{1979ApJ...230..621W,2004JGRA..109.9S15Z}. Together these properties let auroral radio emission be separated comparatively cleanly from stellar and instrumental contamination, so that a single detection can identify the planetary magnetic field.

CMI-driven auroral radio emission has been observed from most magnetized planets in the solar system \citep{1955JGR....60..213B,1998JGR...10320159Z} and from a growing number of ultracool dwarfs (UCDs), which are very low-mass stars and brown dwarfs of spectral type later than M7 \citep[e.g.,][]{2001Natur.410..338B,2016ApJ...818...24K,2017ApJ...846...75P,2023ApJ...951L..43R}. UCDs exhibit intense, periodic, and highly circularly polarized radio bursts in the GHz range, consistent with Jupiter-like auroral current systems driven by large-scale magnetosphere--ionosphere coupling and implying kilogauss surface fields \citep{2007ApJ...663L..25H,2008ApJ...684..644H}. For exoplanets, however, no confirmed detection exists despite extensive campaigns with various ground-based observatories \citep[e.g.,][]{2000ApJ...545.1058B,2009A&A...500L..51L,2011A&A...533A..50L,2021MNRAS.500.4818N,2025A&A...693A.223P}. The most notable candidate remains the tentative circularly polarized signal detected at 14--30~MHz from the $\tau$~Bo\"otis system by \citet{2021A&A...645A..59T} using LOFAR associated with the closely orbiting hot Jupiter $\tau$~Boo~b. However, subsequent follow-up campaigns with both LOFAR and NenuFAR yielded clear non-detections \citep{2023pre9.conf04048T,2024A&A...688A..66T}, likely attributed to the beaming of the radio emission. More recently, \citet{2025A&A...700A.140Z} reported observation of a circularly polarized burst at 50~MHz from HD~189733 using NenuFAR, but no periodicity linked to the planetary orbital or stellar rotation period was found, leaving the origin of the emission uncertain. Similarly, \citet{2026NatAs..10..410T} reanalyzed archival LOFAR survey data using a new interferometric dynamic spectroscopy technique, Radio Interferometric Multiplexed Spectroscopy (RIMS), detecting circularly polarized bursts from several systems consistent with star-planet interactions. However, a stellar origin cannot be ruled out, as intrinsic stellar flares can produce highly polarized coherent radio emissions that resembles the expected signals.

The absence of confirmed detections has motivated substantial theoretical efforts to predict exoplanetary radio powers and guide target selection. A widely applied approach is the empirical radio-magnetic scaling law (RMSL), which relates emitted radio power to the incident magnetic power of the stellar wind intercepted by the planetary magnetosphere, validated across solar system magnetospheres and satellite-planet interactions \citep{1984Natur.310..755D,1999JGR...10414025F,2001Ap&SS.277..293Z}, and predicting powers from hot Jupiters up to $10^{3}$--$10^{7}$ times that of Jupiter \citep{2007P&SS...55..598Z,2018A&A...618A..84Z}. For close-in systems, \citet{2013A&A...552A.119S} developed a star-planet interaction (SPI) model in which a planet in a sub-Alfv\'enic orbit generates Alfv\'en wings that carry Poynting flux upstream to the host star, driving the CMI emission at the stellar surface analogous to the Io-Jupiter radio footprint \citep{1964Natur.203.1008B,1996Sci...274..404C,1998JGR...10320159Z,2004jpsm.book..537S}. Observational searches for SPI-driven emission have yielded a number of candidates \citep[e.g.,][]{2020NatAs...4..577V,2021A&A...645A..77P,2023NatAs...7..569P}, though none have been confirmed. Both the RMSL and SPI models are limited in applicability: the RMSL assumes the radio power is driven by the stellar wind, whereas Jupiter's aurora is powered instead by planetary rotation \citep{2016MNRAS.461.2353N}, while SPI is restricted to sub-Alfv\'enic orbital regions and generates emission near the host star, so it probes the stellar rather than the planetary magnetic field, although the planetary field still shapes the interaction \citep{2018ApJ...854...72T,2024NatAs...8.1359C}.

A third model is based on the Magnetosphere--Ionosphere (M-I) coupling process, originally developed to explain auroral current systems in rapidly rotating solar system gas giants \citep{1979JGR....84.6554H,2001JGR...106.8101H,2001P&SS...49.1067C,2003AnGeo..21.1691C,2003AnGeo..21.1419N,2004AnGeo..22.1799N,2005AnGeo..23..799N}. In this framework, plasma supplied from internal sources (e.g.\ Io for Jupiter) diffuses radially outward under centrifugal forces arising from its corotation, causing the plasma angular velocity $\omega$ to fall below the planetary rotation rate $\Omega_{p}$ through conservation of angular momentum. The resulting velocity shear between the sub-corotating equatorial plasma and the near-rigidly corotating ionosphere drives Pedersen currents that close via field-aligned currents (FACs) linking the two regions. The upward field-aligned currents accelerate electrons into the atmosphere, causing electron precipitation that produces optical auroral emission and CMI-driven radio emission, while the associated torque $\mathbf{J}\times\mathbf{B}$ acts to enforce the corotation of the equatorial plasma.

In the inner region, where the dynamics are dominated by rotation and mass outflow, the plasma angular velocity profile is primarily governed by the Hill--Pontius differential equation \citep{1979JGR....84.6554H,1997JGR...102.7137P}, which balances the ionospheric torque, transmitted to the plasma by the field-aligned currents and acting to restore corotation, against the angular momentum carried outwards by the radially diffusing plasma. In practice this profile is either solved directly from that balance or prescribed empirically as a parametrized shear profile \citep{2004JGRA..109.5212C,2005JGRA..11011209C,2012ApJ...760...59N}. Where the required field-aligned current exceeds the maximum that the local thermal electrons can carry, a field-aligned voltage develops, accelerating electrons and enhancing the precipitating electron energy flux \citep{1973P&SS...21..741K}. Integrating this precipitating electron energy flux over the auroral zone and applying a CMI conversion efficiency of 1\% \citep{1998JGR...10320159Z,2007P&SS...55..598Z,2011JGRA..116.4212L} yields the predicted radio power. This framework has been validated against Jupiter and Saturn \citep{2001P&SS...49.1067C,2003AnGeo..21.1691C} and extended to predict radio emission from Jupiter-like exoplanets by \citet{2011MNRAS.414.2125N,2012MNRAS.427L..75N}, who identified 91 potential candidates for radio observation within 25~pc, and to UCDs by \citet{2012ApJ...760...59N} and \citet{2017MNRAS.470.4274T}, reproducing spectral radio luminosities of $\sim$1~MW~Hz$^{-1}$ consistent with observed values of fast-rotating UCDs.

However, existing M-I coupling models require the magnetic flux function (which describes the magnetospheric field geometry) and plasma mass-loading rate as inputs, parameters that are not observable for exoplanetary systems and substellar objects, and have largely been restricted to Jupiter-like configurations \citep{2011MNRAS.414.2125N}. Models developed for UCDs \citep{2012ApJ...760...59N} prescribe the velocity shear empirically to avoid these inputs, but their predicted radio power still carries the uncertainty of the unknown electron thermal energy and number density that enter through the Knight relation. Their velocity profiles, moreover, are tailored to the observed structure of specific objects, fitted individually at the gas giants and fixed to Jupiter-like values for the UCDs \citep{2004JGRA..109.5212C,2005JGRA..11011209C,2012ApJ...760...59N}. Here we present a revised and simplified M-I coupling model that replaces these unobservable quantities with a single empirical velocity profile, taking the velocity shear itself as the input independent of whether it is driven by rotation or by the stellar-wind interaction, and explores a different, simpler set of parameters. We validate the model against Jupiter and Saturn and apply it to a sample of UCDs. Because the model depends only on the velocity shear and not on its driver, we then extend it to the close-in hot Jupiter $\tau$~Boo~b, providing a unified predictive tool for auroral radio power across diverse exoplanetary and substellar systems to support target selection for the high-sensitivity, low-frequency arrays now being commissioned, such as the Square Kilometre Array (SKA).

\section{Theoretical Framework} \label{sec:framework}
\subsection{Model Formulation} \label{sec:model}

The model rests on three main assumptions: (i) a dipolar magnetic field; (ii) an axisymmetric system; and (iii) a thin, two-dimensional conducting ionosphere in which only the Pedersen current takes part in the coupling. We represent the field as a dipole not to reproduce any target's true, higher-order field, but as the simplest form giving a reasonable first-order estimate. Axisymmetry, the most consequential, captures the total auroral power by treating the system as uniform in longitude, without resolving the morphology of the current and emission; this lets one framework span solar-system planets to substellar objects. We neglect the Hall current, which closes within the ionosphere and does not feed the field-aligned current system.

Following the rotation-driven M-I coupling picture established in past modeling \citep[e.g.][]{1979JGR....84.6554H,2001P&SS...49.1067C}, we estimate the total auroral radio power from the velocity shear between the sub-corotating magnetospheric plasma and the corotating ionosphere. Rather than the detailed, object-specific profiles used in past models, which carry features such as a residual sub-corotation floor and, for Saturn, dips at the moon orbits \citep{2004JGRA..109.5212C,2005JGRA..11011209C,2012ApJ...760...59N}, and cannot be verified for objects lacking in situ data, we employ a simple, generalized form. Besides this velocity profile, the model requires only the rotation rate, radius, equatorial magnetic flux density, and Pedersen conductance, all introduced below. For this velocity profile, we adopt the empirical form of \citet{2001P&SS...49.1067C} for the Jovian magnetospheres, generalized by leaving the corotation-breakdown distance free,
\begin{equation}
\frac{\omega}{\Omega_{p}} = \frac{1}{1 + \left( \frac {\rho}{\alpha} \right)^{n}} \label{eq:omega}
\end{equation}
where $\Omega_{p}$ is the angular velocity of the body, $\rho$ is the cylindrical radial distance from the body center in the equatorial plane, and $\omega$ is the equatorial plasma angular velocity. The scale parameter $\alpha$ sets the characteristic radial distance at which corotation breakdown becomes significant (i.e., where $\omega/\Omega_{p} \sim 0.5$), while the gradient index $n$ controls how sharply the angular velocity transitions into sub-corotation near $\rho = \alpha$. For $\rho \ll \alpha$, the plasma nearly corotates with the body ($\omega/\Omega_{p} \rightarrow 1$), and for $\rho \gg \alpha$ the angular velocity declines with distance, consistent with angular-momentum conservation. Unlike \citet{2001P&SS...49.1067C}, who fixed the breakdown distance at $\alpha = 50\,R_{\rm J}$, we leave $\alpha$ free. Physically, the corotation-breakdown profile is set by the balance between the ionospheric Pedersen torque and the angular momentum of the outflowing magnetospheric plasma \citep{1979JGR....84.6554H,2001P&SS...49.1067C}, so that $\alpha$ and $n$ encode the combined influence of the magnetic field, rotation rate, Pedersen conductance, and plasma mass-loading rate. Rather than deriving the profile from these largely unobservable quantities, we treat $\alpha$ and $n$ as empirical parameters: for Jupiter and Saturn, both are fixed by fitting to in situ measurements (Section~\ref{sec:targets}); for objects without in situ data, they become free parameters of the model.

The main driver of the coupling is the azimuthal velocity of the sub-corotating equatorial plasma in the rest frame of the neutral atmosphere, which corotates rigidly with the planet. On a flux shell at equatorial distance $\rho$, this shear velocity is
\begin{equation}
\left| v_{\rm rel} \right| = \rho\Omega_{p}\left| 1 - \frac{1}{1 + \left( \frac{\rho}{\alpha} \right)^{n}} \right| = \rho\Omega_{p}\left( \frac{\rho}{\alpha} \right)^{n}\left( 1 + \left( \frac{\rho}{\alpha} \right)^{n} \right)^{-1} \label{eq:vrel}
\end{equation}
which vanishes where the plasma corotates and grows substantially in the outer magnetosphere. The equatorial magnetic flux density of the assumed dipole $B_{m}$ decreases with distance as
\begin{equation}
B_{m} = B_{\rm eq}\left( R_{p}/\rho \right)^{3} \label{eq:Bm}
\end{equation}
where $B_{\rm eq}$ is the equatorial surface magnetic flux density and $R_{p}$ is the body's radius. The shear of the plasma across this field induces a dynamo electric field in the magnetosphere
\begin{equation}
\mathbf{E}_{m} = -\,\mathbf{v}_{\rm rel} \times |\mathbf{B}_{m}| \label{eq:Em}
\end{equation}
whose magnitude is greatest when the shear is perpendicular to the local field. This condition provides the maximum electric field, and hence an upper estimate of the coupling strength, at each shell. We adopt this maximum field in subsequent calculations.

To evaluate the ionospheric current and energy dissipation, we map the equatorial dynamo field along the field lines to its ionospheric footprint. Each equatorial shell $L$ maps to a colatitude $\theta$ through the dipole relation $L = \rho/R_{p} = \sin^{-2}\theta$, and conservation of magnetic flux and electric potential perpendicular to a flux tube along the magnetic field line gives the mapped ionospheric field, where $B_{i}$ is the ionospheric flux density at the foot of the same dipole field line:
\begin{equation}
E_{i}(\theta) = E_{m}\,\sqrt{\frac{B_{i}}{B_{m}}} = \left| v_{\rm rel} \right|\sqrt{B_{i}B_{m}} \label{eq:Ei}
\end{equation}
The convergence of the flux tubes raises $E_{i}$ above the equatorial field; $E_{i}$ grows with the relative velocity $v_{\rm rel}$ but weakens as $B_{m}$ falls with distance, so its latitudinal profile is set by the competition between the two. In the ionosphere, this field drives a latitudinal Pedersen current in the meridional plane
\begin{equation}
j_{\theta} = \Sigma_{\rm P}\,E_{i}(\theta) \label{eq:jtheta}
\end{equation}
where $\Sigma_{\rm P}$ is the height-integrated Pedersen conductance.

The conductance $\Sigma_{\rm P}$ is not directly observable for most objects beyond the solar system, yet it sets the strength of the ionospheric currents and therefore the auroral radio power, so we need a systematic way to estimate it for each target. For the gas giants and hot Jupiters, we adopt an empirical power law employed by \citet{2016MNRAS.461.2353N}, which expresses the height-integrated Pedersen conductance in terms of observable stellar and planetary quantities
\begin{equation}
\Sigma_{\rm P} = \kappa\left( \frac{d}{1\,{\rm au}} \right)^{\lambda}\left( \frac{B_{\rm J}}{B_{p}} \right)\left( \frac{L_{\rm XUV\star}}{L_{\rm XUV\odot}} \right)^{\mu} \label{eq:sigmaP}
\end{equation}
with $\kappa = 15.475$, $\lambda = -2.082$, and $\mu = 1/2$, where $d$ is the orbital distance, $B_{p}$ the planetary equatorial magnetic flux density, and $L_{\rm XUV\star}$ the stellar XUV luminosity. The field is normalized to the Jovian equatorial value $B_{\rm J} = 4.28$ G \citep{1998JGR...10311929C}, and the luminosity to the mean solar value $L_{\rm XUV\odot}$ of $10^{27.35}$ erg s$^{-1}$. The scaling captures the competing dependences of the conducting layer: closer orbits and more luminous hosts raise the ionization rate and hence $\Sigma_{\rm P}$, whereas a stronger planetary magnetic field compresses the conducting layer to lower, less ionized altitudes and reduces it, so that canonically $\Sigma_{\rm P} \propto B_{p}^{-1}$. This scaling applies to the stellar-irradiated ionospheres of the gas giants and the hot Jupiter; for the ultracool dwarfs, whose ionospheres are not primarily irradiation-driven, Equation~(\ref{eq:sigmaP}) is not applied and $\Sigma_{\rm P}$ is instead treated as a free parameter. For simplicity, $\Sigma_{\rm P}$ is set to be uniform in latitude, which neglects the local variation in conductance caused by auroral precipitation \citep{2001P&SS...49.1067C,2011MNRAS.414.2125N}.

The Pedersen current transfers angular momentum from the body to the magnetospheric plasma through the associated $\mathbf{J}\times\mathbf{B}$ torque, which acts to restore corotation, and it dissipates energy in the ionosphere as Joule dissipation. The local Joule dissipation rate per unit area in the ionosphere is
\begin{equation}
p_{J}(\theta) = \frac{j_{\theta}^{2}}{\Sigma_{\rm P}} \label{eq:pJ}
\end{equation}
and integrating over both hemispheres of the ionospheric shell of radius $R_{p}$ gives the total dissipated power
\begin{equation}
P_{J} = 4\pi R_{p}^{2}\int_{0}^{\pi/2} p_{J}\sin\theta\,d\theta \label{eq:PJ}
\end{equation}
The estimated Joule dissipation does not itself produce radio emission. Ideally, the auroral radio power would be obtained by resolving the field-aligned electron acceleration, most commonly through the Knight relation \citep{1973P&SS...21..741K}, which links the field-aligned current density to the accelerating potential drop, and applying the cyclotron-maser efficiency ($\sim$1\%), as in previous M-I coupling models \citep[e.g.,][]{2001P&SS...49.1067C,2012ApJ...760...59N,2017MNRAS.470.4274T}. Because the Knight relation reintroduces the unobservable magnetospheric electron density and thermal energy, we instead use only its scaling: the precipitating electron energy flux scales as the square of the current, as does the Joule dissipation, so the two are proportional and the total auroral radio power is a fixed fraction of the dissipated power,
\begin{equation}
P_{r} = \varepsilon P_{J} \label{eq:Pr}
\end{equation}
The efficiency $\varepsilon$ is an empirical parameter, which folds together the conversion of total Joule dissipation into total precipitating electron energy and the conversion of that energy into the total auroral radio power. Rather than assign it from first principles, we fix $\varepsilon$ by requiring it to reproduce the observed auroral radio powers of Jupiter and Saturn. This calibration of $\varepsilon$ is carried out in Section~\ref{sec:validation}.

\subsection{Modeling Targets} \label{sec:targets}

We apply our model to three classes of objects: the solar system gas giants Jupiter and Saturn, which serve as calibration and validation benchmarks; three well-modeled UCDs with confirmed periodic auroral radio emission; and the hot Jupiter $\tau$ Boo b, an exoplanet with a tentative radio detection, as our exoplanetary application. Together, these objects span a wide range of rotation rates, magnetic flux densities, and plasma environments, thereby providing a test of the general applicability of a single framework. The input parameters for all six targets are compiled in Table~\ref{tab:inputs}, taken from observations where available and otherwise fitted or varied over plausible ranges.

\begin{deluxetable}{lcccccc}
\tablecaption{Input Parameters for Modeling Targets\label{tab:inputs}}
\tablehead{\colhead{Parameter} & \colhead{Jupiter} & \colhead{Saturn} & \colhead{LSR J1835} & \colhead{TVLM 513} & \colhead{2M J0036} & \colhead{$\tau$ Boo b}}
\startdata
Target type & Gas giant & Gas giant & UCD & UCD & UCD & Hot Jupiter \\
Radius $R$ ($R_{\rm J}$) & 1.00 & 0.84 & 1.07 & 1.005 & 0.927 & 1.06 \\
Equatorial surface field $B_{\rm eq}$ (G) & 4.28 & 0.21 & $1.5\times10^{3}$ & $1.5\times10^{3}$ & $8.5\times10^{2}$ & 4 \\
Rotation period $P_{\rm rot}$ (h) & 9.925 & 10.7 & 2.845 & 1.96 & 3.08 & 79.2 \\
Pedersen conductance $\Sigma_{\rm P}$ (mho) & 0.5 & 2.8 & \multicolumn{3}{c}{0.01--10000} & $10^{3}$--$10^{8}$ \\
\cline{4-6}
Scale parameter $\alpha$ (object radii) & 30 & 20 & \multicolumn{3}{c}{1--1800} & 1--100 \\
\cline{4-6}
Gradient index $n$ & 2.26 & 1.34 & \multicolumn{4}{c}{1--10} \\
\cline{4-7}
Distance from host star $d$ (au) & 5.2 & 9.54 & \nodata & \nodata & \nodata & 0.0462 \\
Distance from Earth $s$ (pc) & \nodata & \nodata & 5.7 & 10.6 & 8.8 & 15.6 \\
References & 1,2 & 3,4 & 5,6,7 & 5,6 & 5,6 & 8,9 \\
\enddata
\tablecomments{Radii are in Jovian radii; magnetic flux densities are in Gauss ($1\ \mathrm{G} = 10^{-4}$ T); $\alpha$ is in units of each object's own radius. For the UCDs, $\alpha$, $n$, and $\Sigma_{\rm P}$ are unconstrained and varied over the ranges shown; for $\tau$ Boo b, $\Sigma_{\rm P}$ is centered on the Equation~(\ref{eq:sigmaP}) estimate ($\approx 10^{5}$ mho) and varied about it. Dashes denote quantities that do not apply.}
\begingroup\catcode`\&=12\relax
\tablerefs{(1) \citealt{2001P&SS...49.1067C}; (2) \citealt{2022JGRA..12730312N}; (3) \citealt{2003AnGeo..21.1691C}; (4) \citealt{2010JGRA..11511317M}; (5) \citealt{2012ApJ...760...59N}; (6) \citealt{2017MNRAS.470.4274T}; (7) \citealt{2023Natur.619..272K}; (8) \citealt{1997ApJ...474L.115B}; (9) \citealt{2021A&A...645A..59T}.}
\endgroup
\end{deluxetable}

\begin{figure}
\centering
\includegraphics[width=\textwidth]{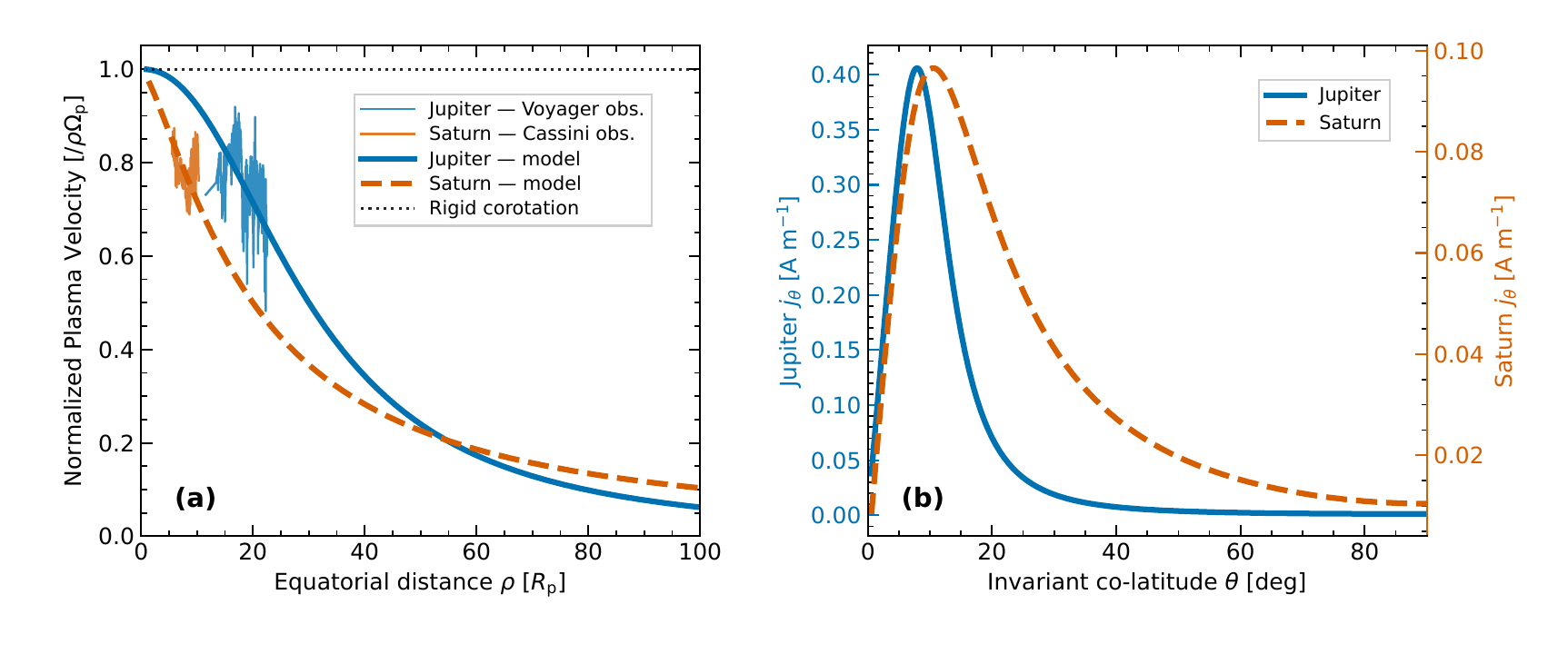}
\caption{(a) Plasma azimuthal velocity normalized to the corotation velocity $\rho\Omega_{p}$ as a function of equatorial distance $\rho$ in units of body radii $R_{p}$. Thin blue and orange curves show spacecraft observations at Jupiter (Voyager; \citealt{1979Natur.280..803M}) and Saturn (Cassini; \citealt{2008JGRA..11312218W}), respectively. Thick blue solid and orange dashed curves are the fits of Equation~(\ref{eq:omega}), with $(\alpha,n) = (30\,R_{\rm J},\,2.26)$ for Jupiter and $(20\,R_{\rm S},\,1.34)$ for Saturn. The horizontal black dotted line marks rigid corotation. (b) Latitudinal Pedersen current density $j_{\theta}$ as a function of invariant colatitude $\theta$, for Jupiter (blue, left axis) and Saturn (orange dashed, right axis).\label{fig:fig1}}
\end{figure}

\textbf{Gas giants.} Jupiter and Saturn are the benchmarks of the model and the only targets for which the plasma angular velocity is measured in situ by spacecraft; their well-characterized, rotationally driven auroral emission makes them natural validation cases. Both are rapid rotators, with rotation periods of 9.925 h and 10.7 h. Their equatorial surface magnetic flux densities $B_{\rm eq}$, 4.28 G and 0.21 G, differ by more than an order of magnitude, so reproducing both radio powers with one framework is a strong constraint. Figure~\ref{fig:fig1}(a) shows the normalized azimuthal velocity measured at Jupiter by Voyager \citep{1979Natur.280..803M} and at Saturn by Cassini \citep{2008JGRA..11312218W}. In both magnetospheres, the plasma corotates with the planet in the inner region. It then falls progressively below corotation with distance because the ionospheric torque transmitted by the field-aligned currents cannot supply angular momentum fast enough to keep the outward-moving plasma in rigid corotation \citep{1979JGR....84.6554H,2001P&SS...49.1067C}. Jupiter holds near-rigid corotation out to about 20 $R_{\rm J}$ before breaking down, while Saturn departs closer in, near 5--11 $R_{\rm S}$. Both profiles are captured by the empirical fit of Equation~(\ref{eq:omega}). For Jupiter, we set $\alpha = 30\,R_{\rm J}$ and the best fit yields $n \approx 2.26$, while for Saturn we set $\alpha = 20\,R_{\rm S}$ and obtain $n \approx 1.34$, the smaller $\alpha$ marking Saturn's earlier corotation breakdown. The Pedersen conductance is computed from Equation~(\ref{eq:sigmaP}) using each planet's magnetic flux density and its orbital distance from the Sun, 5.2 au and 9.54 au, giving 0.5 mho for Jupiter and 2.8 mho for Saturn, both consistent with independent modeling and observations in previous studies \citep{2010JGRA..11511317M,2022JGRA..12730312N}.

\textbf{Ultracool dwarfs.} The three UCDs (LSR J1835+3259, TVLM 513-46546, and 2MASS J00361617+1821104; hereafter LSR J1835, TVLM 513 and 2M J0036) are late-M to L objects that behave as scaled-up analogues of the Jovian auroral system. Previous observations indicate that each UCD produces intense, highly circularly polarized radio bursts at GHz frequencies, recurring precisely at its rotation period, consistent with rotationally-driven M--I coupling \citep{2007ApJ...663L..25H,2008ApJ...684..644H,2015Natur.523..568H}. In particular, resolved radio imaging of LSR J1835 shows that it hosts radiation belts reminiscent of those of Earth and Jupiter \citep{2023Natur.619..272K,2023Sci...381.1120C}. The GHz auroral radio emission frequency implies kilogauss surface magnetic flux densities through the electron-cyclotron maser relation, giving inferred equatorial surface magnetic flux densities $B_{\rm eq}$ of 1.5, 1.5, and 0.85 kG for LSR J1835, TVLM 513, and 2M J0036, respectively, with peak burst powers of $7.1\times10^{15}$, $2.2\times10^{16}$, and $6.0\times10^{15}$ W \citep{2012ApJ...760...59N,2017MNRAS.470.4274T}, far above any solar system planet. They are rapid rotators, with periods of 2.845 h, 1.96 h, and 3.08 h, and this fast rotation is what sustains the strong M-I coupling current and hence the powerful aurorae. Because no in situ plasma measurements exist, the velocity profile cannot be constrained, and both free parameters of Equation~(\ref{eq:omega}) are varied: the gradient index is varied over $n = 1\text{--}10$ for all three, and the scale parameter is varied over $\alpha = 1\text{--}1800\,R_{\rm UCD}$, spanning the plausible extent of their unknown magnetospheres. Equation~(\ref{eq:sigmaP}) is calibrated for planetary ionospheres irradiated by a host star and is not applied to the UCDs. The Pedersen conductance is therefore not computed but varied over $\Sigma_{\rm P} = 0.01\text{--}10^{4}$ mho, a deliberately wide range that extends well beyond the Jupiter and Saturn values.

\textbf{$\tau$ Boo b.} Our exoplanetary application is $\tau$ Boo b, a close-in gas giant orbiting the F7V star $\tau$ Bo\"otis A at just 0.0462 au \citep{1997ApJ...474L.115B}. The tentative 14--30 MHz LOFAR signal reported by \citet{2021A&A...645A..59T}, if originating from planetary CMI emission, motivates the adoption of an equatorial surface magnetic flux density of approximately 4 G, assuming a dipolar field. The planet is expected to be tidally locked, so its rotation period is set equal to the orbital period of approximately 79.2 h, far slower than the other targets. Despite this slow rotation, our model can parameterize the velocity shear independently of its driver, whether rotational or sustained by the stellar-wind interaction. Because the velocity profile is unconstrained, we vary the gradient index over $n = 1\text{--}10$ and the scale parameter over $\alpha = 1\text{--}100\,R_{p}$, the narrower range reflecting the compact magnetosphere expected when strong stellar-wind pressure confines the field of a close-in planet \citep{2016MNRAS.461.2353N}. In addition to influencing the magnetospheric plasma dynamics, the close orbit places the planet in the strongly irradiated stellar XUV regime for which Equation~(\ref{eq:sigmaP}) was extended, and the scaling returns $\Sigma_{\rm P} \approx 1\times10^{5}$ mho. Because this estimate carries a large uncertainty, we vary $\Sigma_{\rm P}$ over $10^{3}\text{--}10^{8}$ mho. Finally, the radio powers reported by \citet{2021A&A...645A..59T} serve as the observational upper and lower limits ($P_{\rm obs} = 6.3\times10^{14}\text{--}2.0\times10^{16}$ W) against which the model result is compared.

\section{Modelling Results} \label{sec:results}
\subsection{Validation with Solar System Gas Giants} \label{sec:validation}

Using the velocity profiles fitted to the Voyager and Cassini data (Figure~\ref{fig:fig1}a), we computed the M-I coupling quantities for each planet and compared them with observations and with previous M--I coupling models, and used the comparison to fix the efficiency $\varepsilon$.

The relative velocity between the sub-corotating plasma and the corotating ionosphere is near zero in the inner magnetosphere and rises to several hundred kilometers per second in the outer magnetosphere, larger at Jupiter than at Saturn due to its stronger magnetic flux density and faster rotation. The mapped polar ionospheric electric field, and therefore the Pedersen current it drives, does not grow monotonically but peaks in the middle magnetosphere: $v_{\rm rel}$ grows with distance while the equatorial field $B_{m}$ falls as $\rho^{-3}$, so their product $v_{\rm rel}B_{m}$ is largest at intermediate distances. The polar ionospheric electric field reaches 0.81 V m$^{-1}$ at colatitude $\theta = 7.92^{\circ}$ ($\rho \approx 53\,R_{\rm J}$) for Jupiter and 0.034 V m$^{-1}$ at $\theta = 10.53^{\circ}$ ($\rho \approx 30\,R_{\rm S}$) for Saturn, and the corresponding Pedersen current density peaks at 0.40 A m$^{-1}$ and 0.10 A m$^{-1}$, respectively (Figure~\ref{fig:fig1}b). Jupiter's current is concentrated in a narrow latitudinal range, while Saturn's is spread over a broader range, because its more gradual corotation breakdown ($n = 1.34$, versus 2.26 for Jupiter) distributes the velocity shear, and hence the driving field, over a wider radial range.

This latitudinal structure agrees with the more detailed M--I coupling models of \citet{2002P&SS...50..717C} for Jupiter and \citet{2004JGRA..109.5212C} for Saturn. \citet{2002P&SS...50..717C} give the dipole-field case explicitly, and their Jupiter Pedersen current peaks at $\theta \approx 8^{\circ}$ (their Fig.~4a), matching our $7.9^{\circ}$; their current-sheet field shifts the peak to $\theta \approx 16^{\circ}$. \citet{2004JGRA..109.5212C} model Saturn with a multipole field plus a ring current and place the maximum near $\theta \approx 13^{\circ}$; the offset to our results reflects the more stretched field. The peak current densities agree to within a factor of two (Jupiter 0.40 vs their 0.22 A m$^{-1}$; Saturn 0.10 vs their 0.096 A m$^{-1}$), the residual difference follows from these field models and the different conductances (0.5 mho for Jupiter and 2.8 mho for Saturn here, versus the effective values of $\Sigma_{\rm P}^{*} = 0.25$ mho for Jupiter and 1 mho for Saturn in the Cowley models). In both cases, the maximum maps to the middle magnetosphere, and the agreement in the large-scale morphology and peak location shows that the model captures the dominant electrodynamic structure of both systems.

Integrating the Joule dissipation over the ionosphere (Equation~(\ref{eq:pJ})) gives total dissipated powers of $\approx 4.6 \times 10^{14}$ W for Jupiter and $\approx 1.5 \times 10^{13}$ W for Saturn (Table~\ref{tab:validation}). The corresponding rotation-driven Joule powers of previous M--I coupling models are $\approx 4.8$--$10.8 \times 10^{14}$ W for Jupiter \citep{2005JGRA..11011209C} and $\approx 4.6$--$8 \times 10^{12}$ W for Saturn \citep{2004JGRA..109.5212C}, so our estimates agree within a factor of about three. Our model therefore reproduces the global power budget of rotationally driven M--I coupling without requiring the plasma mass-loading rate or the magnetic flux function as explicit inputs.

\begin{table}[ht]
\caption{Modeled and Observed Power Budgets for Jupiter and Saturn\label{tab:validation}}
\centering
\begin{tabular}{lcc}
\toprule
Quantity & Jupiter & Saturn \\
\midrule
Joule dissipation, this study (W) & $4.6\times10^{14}$ & $1.5\times10^{13}$ \\
Joule dissipation, previous model (W) & $4.8$--$10.8\times10^{14}$ & $4.6$--$8\times10^{12}$ \\
Observed radio power (W) & $\sim10^{10}$ & $\sim10^{8}$ \\
\bottomrule
\end{tabular}
\par\medskip
\begin{minipage}{\textwidth}
\footnotesize \textsc{Note.}---Previous-model Joule powers are the closed-field (rotation-driven) atmospheric-heating powers, summed over both hemispheres, from \citet{2005JGRA..11011209C} for Jupiter and \citet{2004JGRA..109.5212C} for Saturn; the ranges span the two cases considered in each study. Observed CMI radio powers are from \citet{2007P&SS...55..598Z}.
\end{minipage}
\end{table}

These total dissipated powers fix the efficiency $\varepsilon$ (Equation~(\ref{eq:Pr})). Comparing them with the observed CMI radio powers of $\sim 10^{10}$ W for Jupiter and $\sim 10^{8}$ W for Saturn \citep{2007P&SS...55..598Z} gives $\varepsilon$ in the range $10^{-5}$--$10^{-4}$. Saturn's aurora is organized largely by solar-wind coupling at the open-closed field-line boundary, though a rotation-driven component is also present \citep{2008Natur.453.1083S}; because the rotation-driven coupling dominates at Jupiter, Jupiter provides the physically matched anchor for $\varepsilon$. We adopted the upper value, $\varepsilon = 10^{-4}$, as an upper bound on the predicted radio power, and applied it unchanged to the ultracool dwarfs and to $\tau$ Boo b in the following sections.

\subsection{Application to Ultracool Dwarfs (UCDs)} \label{sec:ucd}

\begin{figure}
\centering
\includegraphics[width=\textwidth]{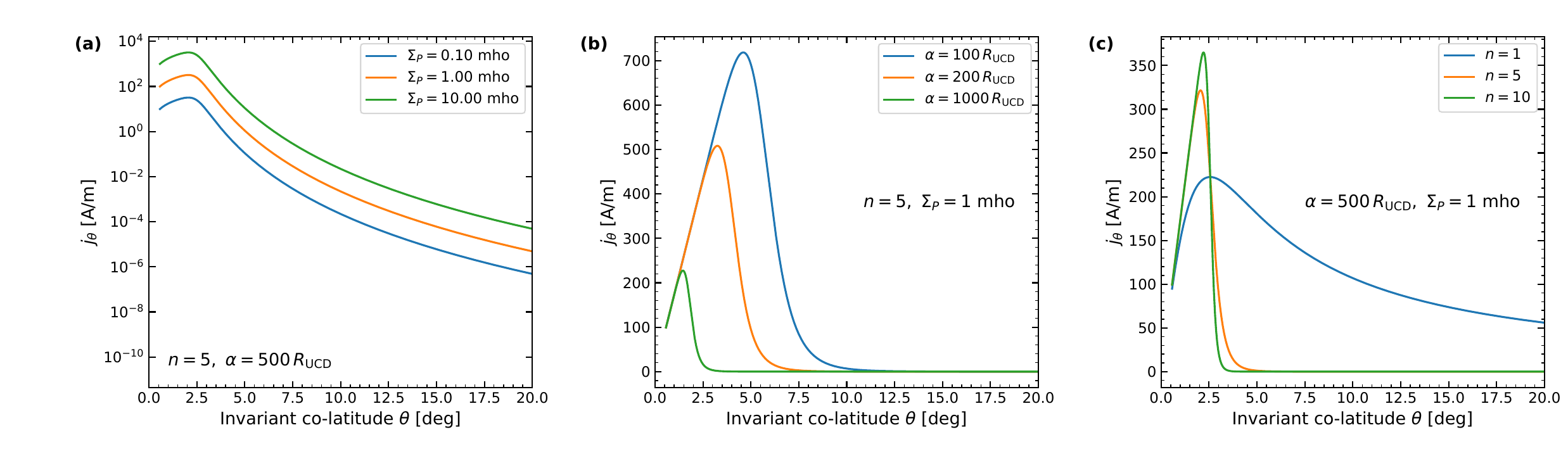}
\caption{Latitudinal Pedersen current density $j_{\theta}$ of LSR J1835 as a function of invariant colatitude $\theta$. (a) Dependence on the Pedersen conductance $\Sigma_{\rm P} = 0.1$, $1$, $10$ mho with $n = 5$ and $\alpha = 500\,R_{\rm UCD}$. The vertical axis is logarithmic. The conductance scales the magnitude of the current and leaves the profile shape unchanged. (b) Dependence on the scale parameter $\alpha = 100$, $200$, $1000\,R_{\rm UCD}$ with $n = 5$ and $\Sigma_{\rm P} = 1$ mho. Smaller $\alpha$ strengthens and broadens the current and shifts it equatorward. (c) Dependence on the gradient index $n = 1$, $5$, $10$ with $\alpha = 500\,R_{\rm UCD}$ and $\Sigma_{\rm P} = 1$ mho. Larger $n$ sharpens the current into a higher, more poleward peak.\label{fig:fig2}}
\end{figure}

We applied the model to the three UCDs, using LSR J1835 as the representative case for the field and current structure. No in situ plasma data exist, so both velocity profile parameters (the gradient index $n$ and the scale parameter $\alpha$) are free, and because Equation~(\ref{eq:sigmaP}) does not apply to these substellar ionospheres, the Pedersen conductance is a third free parameter. Figure~\ref{fig:fig2} shows the latitudinal Pedersen current density $j_{\theta}$ of LSR J1835 and how it responds to $\Sigma_{\rm P}$, $\alpha$, and $n$.

Because $j_{\theta} = \Sigma_{\rm P}E$, the conductance scales the current amplitude without altering its shape (Figure~\ref{fig:fig2}a). The velocity profile instead sets the morphology. A smaller $\alpha$ moves corotation breakdown closer to the object, mapping the current peak to higher colatitude and broadening it into a stronger, wider band (Figure~\ref{fig:fig2}b), whereas a larger $\alpha$ confines a weaker current to a narrow region near the pole. A larger $n$ steepens the angular-velocity gradient, concentrating the current into a higher, more poleward peak (Figure~\ref{fig:fig2}c), while a low $n$ produces a broader, lower peak farther equatorward. Intense, pole-concentrated currents, and hence the strongest aurorae, therefore arise from steep gradients, compact breakdown scales, and elevated conductance.

\begin{figure}
\centering
\includegraphics[width=\textwidth]{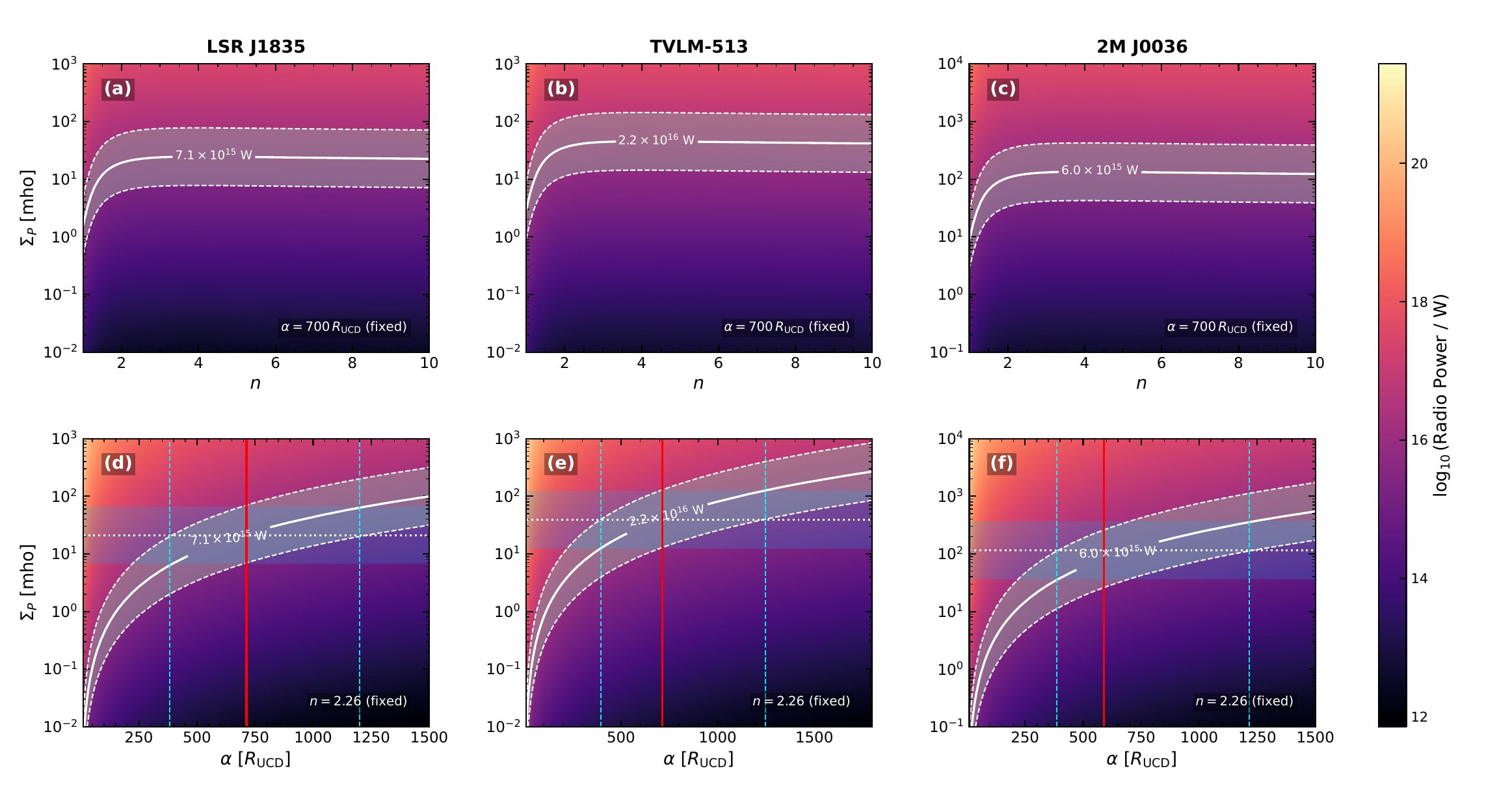}
\caption{Modeled auroral radio power of LSR J1835 (left), TVLM 513 (center), and 2M J0036 (right), shown as $\log_{10}$(radio power in watts) on the color scale. (a--c) Power against the gradient index $n$ and the Pedersen conductance $\Sigma_{\rm P}$ with $\alpha = 700\,R_{\rm UCD}$. (d--f) Power versus the scale parameter $\alpha$ and $\Sigma_{\rm P}$ with $n = 2.26$. In every panel the white solid curve marks each object's observed burst power ($7.1\times10^{15}$, $2.2\times10^{16}$, and $6.0\times10^{15}$ W) and the white dashed curves its $\pm0.5$ dex uncertainty band. In (d--f) the horizontal dotted line marks the conductance that reproduces the observed power ($\Sigma_{\rm P} = 21$, $39$, and $116$ mho), the shaded horizontal band its $\pm0.5$ dex range, and the vertical lines the resulting range of $\alpha$; the red vertical line marks the theoretial magnetopause standoff distance $R_{\rm mp}$ for reference.\label{fig:fig3}}
\end{figure}

To compare with observations, we integrated the dissipation to obtain a total auroral radio power (Equations~(\ref{eq:pJ}) and~(\ref{eq:PJ})) and mapped it across the free parameters, holding one velocity parameter fixed in each sweep. We treat the UCDs as a worked case: we adopt $n = 2.26$, the value fitted to Jupiter, since the UCDs are Jupiter-like rotationally
driven systems, and take $\alpha = 700\,R_{\rm UCD}$ as a representative corotation-breakdown scale. Both are reference choices, and we assess below how far the observed power
actually constrains them. Figure~\ref{fig:fig3} shows the resulting power for all three UCDs.

Figure~\ref{fig:fig3}(a--c) shows the power versus $n$ and $\Sigma_{\rm P}$ with $\alpha = 700\,R_{\rm UCD}$; in each panel the white solid curve marks the object's observed burst power and the white dashed curves a $\pm 0.5$ dex uncertainty band about it, which we assign to bracket burst-to-burst variability and flux-calibration scatter. For any conductance, the power falls with increasing $n$ and becomes independent of it for $n \gtrsim 2$. Once the corotation breakdown profile of Equation~(\ref{eq:omega}) is steep enough, the power saturates. Both regimes can reproduce the observed burst power for some conductance, but only in the saturated regime does the power depend on $\Sigma_{\rm P}$ alone. We adopt $n = 2.26$, the Jovian value, since the UCDs are Jupiter-like rotationally driven systems (Section~\ref{sec:targets}).

At $n = 2.26$ and the fiducial $\alpha = 700\,R_{\rm UCD}$, reproducing each object's observed burst power requires $\Sigma_{\rm P} = 21$, $39$, and $116$ mho for LSR J1835, TVLM 513, and 2M J0036, respectively (horizontal dotted lines in Figure~\ref{fig:fig3}(d--f)). Propagating the $\pm 0.5$ dex power uncertainty, these map to conductance bands of $6.7\text{--}66.9$, $12.4\text{--}123.6$, and $36.6\text{--}365.7$ mho (shaded in Figure~\ref{fig:fig3}(d--f)). 2M J0036 requires the largest conductance because, at a fixed velocity profile, the integrated power scales as $P \propto \Sigma_{\rm P}\,B_{\rm eq}^{2}\,\Omega_{p}^{2}\,R_{p}^{4}$ (Equations~(\ref{eq:Ei}), (\ref{eq:jtheta}), and (\ref{eq:pJ})--(\ref{eq:Pr})), so its weaker field and slower rotation relative to the other two UCDs lower the power, and a larger conductance is needed to reach a comparable value. This is reinforced by its atmosphere: as the only L dwarf in the sample, 2M J0036 is cooler and dustier than the M dwarfs LSR J1835 and TVLM 513, and atmospheric models predict that its mineral clouds, which thicken toward lower temperatures, provide an additional ionization channel through grain collisions and discharge \citep{2011ApJ...737...38H,2011ApJ...727....4H,2013ApJ...767..136H}, making the higher conductance plausible.

These conductances exceed the $\sim 1\text{--}2$ mho obtained by \citet{2017MNRAS.470.4274T}, who obtain their value from a parametric study, varying both the Pedersen conductance and the plasma mass-loading rate and finding the combinations that reproduce the observed radio luminosities; this gives about $1\text{--}2$ mho together with a high mass-loading rate ($\sim 10^{5}$ kg s$^{-1}$ for a closed magnetosphere and $\sim 10^{3}$ kg s$^{-1}$ for an open magnetosphere). Because the luminosity constrains only this combination, the conductance is not determined on its own. Our model carries no mass-loading term, but it does not constrain the conductance more directly than the \citet{2017MNRAS.470.4274T} model; rather, it relocates the uncertainty from the unobservable mass-loading rate to the shape of the velocity profile. The offset between the two therefore reflects this methodological difference and our adopted velocity profile rather than an independent measurement of the ionospheric conductance.

Because our model treats the Pedersen conductance as a free parameter rather than deriving it, the inferred value is meaningful only if it is physically achievable. Conductances of tens to about a hundred mho are possible for a UCD ionosphere if auroral precipitation supplements the weak thermal ionization of these cool atmospheres. That thermal baseline is carried by alkali and alkaline-earth metals, principally Na$^{+}$, K$^{+}$, and Ca$^{+}$ in the rarefied upper atmosphere, with Mg$^{+}$ and Fe$^{+}$ added in the deeper layers of the warmer dwarfs, the electron donors predicted by cloud-forming (DRIFT-PHOENIX) model atmospheres \citep{2015MNRAS.454.3977R}, which keep the rarefied upper layers magnetically coupled to the magnetosphere. The strong fields and rapid rotation of UCDs sustain field-aligned voltages up to $\sim 1$ MV \citep{2017MNRAS.470.4274T}, accelerating electrons to the 5 keV--1 MeV energies at which the electron-cyclotron-maser operates \citep{1985ARA&A..23..169D}, so these beams penetrate deeply and drive impact ionization \citep{2024ApJ...966...58P}, raising the conductance above its thermal value. A latitudinally uniform conductance, adopted here as in earlier models, cannot capture this auroral zone enhancement \citep{2001P&SS...49.1067C,2011MNRAS.414.2125N}. Because these UCDs are isolated, with no host star to photoionize their upper atmospheres, the ionization is internal, driven by thermal processes and the aurora rather than by external XUV.

Figure~\ref{fig:fig3}(d--f) shows the power versus $\alpha$ and $\Sigma_{\rm P}$ at fixed $n = 2.26$. A smaller $\alpha$ forces corotation breakdown closer to the object and steepens the radial shear. Because $E \propto v_{\rm rel}B$, this rapid rise in shear outweighs the falling magnetic flux density with equatorial distance, so the current and the auroral radio power increase (cf.\ Figure~\ref{fig:fig2}b). The observed power (within $\pm 0.5$ dex) is matched along a band in the $(\alpha,\Sigma_{\rm P})$ plane, so the radio data alone fix neither parameter. The same observed power can be produced by a compact breakdown at small $\alpha$ with a low conductance or by an extended one at large $\alpha$ with a high conductance. At the representative conductance (horizontal dotted line), this band spans $\alpha \approx 382\text{--}1199\,R_{\rm UCD}$ for LSR J1835, $397\text{--}1246$ for TVLM 513, and $387\text{--}1215$ for 2M J0036 (vertical lines). These scales occupy a large fraction of the objects' magnetospheres, far larger than the few tens of $R_{p}$ breakdown scales of the gas giants, as expected for the extended systems of rapidly rotating, strongly magnetized UCDs. The parameter $\alpha$ marks the distance at which rigid corotation can no longer be maintained, and its physical counterpart is the corotation-breakdown distance, or Hill distance $\rho_{\rm H}$ \citep{1979JGR....84.6554H},
\begin{equation}
\frac{\rho_{\rm H}}{R_{\rm UCD}} = \left( \frac{2\pi\Sigma_{\rm P}B_{\rm eq}^{2}R_{\rm UCD}^{2}}{\dot{M}} \right)^{1/4} \label{eq:hill}
\end{equation}
where $\dot{M}$ is the plasma mass-loading rate. Because $\rho_{\rm H}$ scales as $(\Sigma_{\rm P}/\dot{M})^{1/4}$ and $\dot{M}$ cannot be observed for these objects, we adopt the $\Sigma_{\rm P}/\dot{M}$ ratio of \citet{2012ApJ...760...59N} and quote values set by the field and rotation: $\rho_{\rm H} \approx 800$, $775$, and $560\,R_{\rm UCD}$ for LSR J1835, TVLM 513, and 2M J0036, respectively. The corresponding magnetopause standoff distance follows from the pressure balance between the internal planetary magnetic pressure and the total external pressure of the ambient plasma flow (the interstellar wind for an isolated UCD, or the stellar wind for an exoplanet),
\begin{equation}
\frac{R_{\rm mp}}{R_{p}} = \left[ \frac{k_{m}^{2}B_{\rm eq}^{2}}{2\mu_{0}\left( p_{\rm th} + p_{\rm dyn} + p_{\rm mag} \right)} \right]^{1/6} \label{eq:pbalance}
\end{equation}
where $p_{\rm th}$, $p_{\rm dyn}$, and $p_{\rm mag}$ are the thermal, dynamic, and magnetic pressures of the external flow, and the constant $k_{m} = 2.44$ accounts for the enhancement of the field by magnetopause currents \citep{2012ApJ...760...59N,2016MNRAS.461.2353N}. For the three UCDs, pressure balance with the local interstellar cloud gives $R_{\rm mp} \approx 710\text{--}820$, $710\text{--}820$, and $590\text{--}680\,R_{\rm UCD}$. For all three objects, the broad inferred $\alpha$ range comfortably contains both $\rho_{\rm H}$ and $R_{\rm mp}$.

Because this inferred range is broad and degenerate with the mass-loading rate through the Hill relation, and would change under a different starting point or a different choice of $n$ or $\alpha$, we do not treat it as a measurement of $\alpha$. Instead, for the analysis that follows we adopt $R_{\rm mp}$ as the upper limit of $\alpha$: the magnetopause is the outer boundary within which corotation breakdown must occur, so it bounds $\alpha$ from above, and unlike the Hill radius it does not depend on the unconstrained mass-loading rate. Taking $\alpha$ as $R_{\rm mp}$ therefore turns the inferred scale into a constraint on the external plasma flow. Unlike the mass-loading rate, which requires knowledge of the internal plasma source, $\alpha$ can be estimated through $R_{\rm mp}$ from the field strength and the ambient pressure. Regardless of the particular $n$ and $\alpha$ adopted, this worked case parametrizes the observed emission in terms of physical quantities, returning the plausible magnetospheric size and the associated conductance for each object.

\subsection{Application to a Hot Jupiter} \label{sec:tauboo}

As for the ultracool dwarfs, the plasma environment of $\tau$ Boo b remains relatively unconstrained, so we varied the velocity-profile parameters $\alpha$ and $n$. When varying $n$, we fixed $\alpha = 10\,R_{p}$, and when varying $\alpha$ we fixed $n = 2.26$ (the Jovian value). The reference $\alpha = 10\,R_{p}$ is a compact corotation-breakdown scale, more compressed even than Saturn's ($\alpha = 20\,R_{p}$). This reflects the extreme confinement expected for a planet at just 0.0462 au in the strong stellar wind of $\tau$ Bo\"otis \citep{2012MNRAS.423.3285V}: the close orbit and high wind mass-loss ($\sim$135 times solar) drive a ram pressure of $\sim 6\times10^{-5}$ Pa at the planet \citep{2016MNRAS.459.1907N}, roughly six orders of magnitude above the solar-wind value at Jupiter, compressing the magnetosphere to only a few planetary radii. From Equation~(\ref{eq:sigmaP}), the Pedersen conductance is $\Sigma_{\rm P} \approx 1\times10^{5}$ mho, larger than for the gas giants and the UCDs: at this proximity, the planet is bathed in intense stellar XUV radiation that strongly ionizes its ionosphere, and the scaling's steep inverse dependence on orbital distance raises the conductance accordingly. We focus on the total auroral radio power and its dependence on $\alpha$, $n$, and $\Sigma_{\rm P}$.

\begin{figure}
\centering
\includegraphics[width=\textwidth]{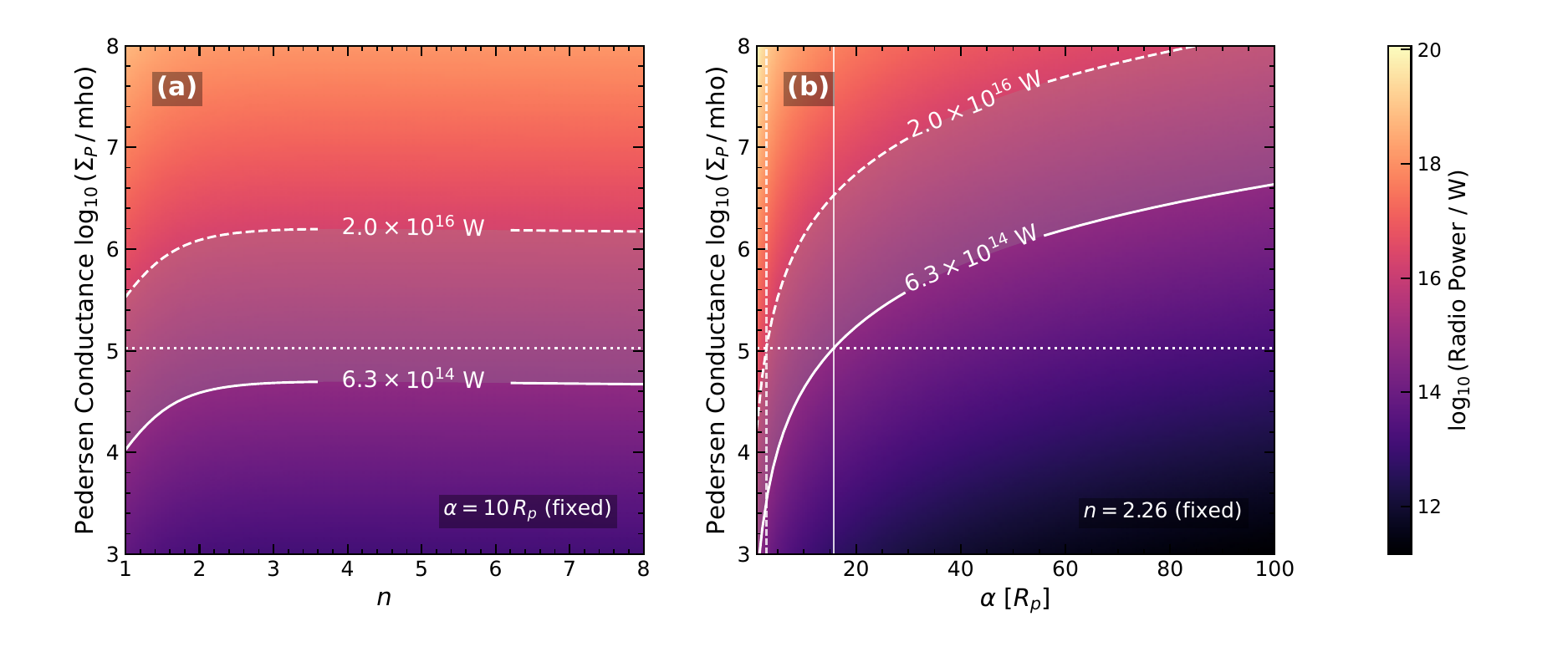}
\caption{Modeled auroral radio power of $\tau$ Boo b, shown as $\log(\text{radio power}/\,\mathrm{W})$ on the color scale, as a function of the free parameters $\alpha$, $n$, and $\Sigma_{\rm P}$. (a) Power versus the gradient index $n$ and the Pedersen conductance $\Sigma_{\rm P}$ with $\alpha = 10\,R_{p}$. (b) Power versus the scale parameter $\alpha$ and $\Sigma_{\rm P}$, with $n = 2.26$. In both panels, the white solid and dashed curves mark the lower and upper bounds of the radio power detected by \citet{2021A&A...645A..59T}, $6.3\times10^{14}$ W and $2.0\times10^{16}$ W, and the horizontal dotted line marks the conductance $\Sigma_{\rm P} \approx 1\times10^{5}$ mho estimated by Equation~(\ref{eq:sigmaP}). In (b), the vertical white solid and dashed lines bound the range $\alpha \approx 2.86\text{--}15.68\,R_{p}$ over which the estimated conductance reproduces the observed power.\label{fig:fig4}}
\end{figure}

Figure~\ref{fig:fig4}a shows the radio power as a function of $n$ and $\Sigma_{\rm P}$ with $\alpha = 10\,R_{p}$. As in the UCD case, for a given conductance, the power decreases with increasing $n$ and levels off for $n \gtrsim 2$, so once the corotation breakdown is sufficiently steep, the output becomes essentially independent of $n$. At the conductance given by the scaling ($\Sigma_{\rm P} \approx 10^{5}$ mho, held fixed), the observed luminosity is then reproduced for any $n$ in this saturated regime. The framework thus reproduces the observed emission whenever a sufficiently steep velocity shear is present, regardless of what drives it.

Figure~\ref{fig:fig4}b shows the radio power as a function of $\alpha$ and $\Sigma_{\rm P}$ with $n = 2.26$. At fixed $\Sigma_{\rm P}$, smaller $\alpha$ steepens the radial shear and strengthens the M-I coupling, raising the power. Reproducing both the observed radio power and the scaled conductance restricts the scale parameter to $\alpha \approx 2.86\text{--}15.68\,R_{p}$, and the small lower limit points to a compressed magnetosphere only a few planetary radii across.

With $\alpha$ again representing the magnetopause standoff distance $R_{\rm mp}$, as adopted for the UCDs, the inferred range constrains the magnetospheric size. Inverting the pressure balance of Equation~(\ref{eq:pbalance}) with the equatorial flux density $B_{\rm eq} = 4$ G maps our estimated range $\alpha \approx 2.86\text{--}15.68\,R_{p}$ onto external stellar-wind pressures $P_{\rm ext} \approx 2.55\times10^{-8}\text{--}6.92\times10^{-4}$ Pa, the higher pressure corresponding to a more compressed magnetosphere.

This external pressure range agrees with independent magnetohydrodynamic (MHD) models of $\tau$ Bo\"otis's wind, which propagate the wind outward from the star's observed surface magnetic map to give the pressure at the planet's orbit. \citet{2016MNRAS.459.1907N} obtain a total stellar wind pressure of $\sim 0.8\text{--}1.6\times10^{-4}$ Pa, well within our inferred range, and an average magnetopause standoff distance of $R_{\rm mp} \approx 3.6\,R_{p}$, which also falls within our $\alpha$ range, even though they adopt a stronger planetary field (14 G versus our 8 G polar; \citealt{1992AREPS..20..289B}). Their standoff distance varies by only $\sim 3\%$ across their eight epochs from 2009 to 2015, over which the star's field cycles rapidly on its suggested $\sim 240$-day magnetic cycle measured from spectropolarimetric monitoring of the host star \citep{2016MNRAS.459.4325M,2018MNRAS.479.5266J}. Unlike Nicholson et al. (2016) polytropic wind, the model of \citet{2026MNRAS.546f2070E} is Alfv\'en-wave-driven (an AWSoM model) and built from a stellar magnetic map taken at the same epoch as the \citet{2021A&A...645A..59T} radio detection. Because the star's surface field recovered by Zeeman-Doppler Imaging (ZDI) underestimates the true field \citep{2015ApJ...813L..31Y,2018MNRAS.480..477V}, they consider four wind models: three that scale the star's ZDI surface field by factors of 1, 10 and 100 and one that enhances the Alfv\'en-wave energy flux, the energy carried outward by magnetic (Alfv\'en) waves launched at the stellar surface. These give total pressures from $\sim 1.7\times10^{-6}$ Pa to $\sim 1.7\times10^{-3}$ Pa. Three of the four fall within our estimated pressure range; only the extreme 100$\times$ field scaling lies above it, which \citet{2026MNRAS.546f2070E} include to study how the radio flux scales with increasing magnetic field strength rather than as a prediction for $\tau$ Boo b itself.

Overall, the agreement between our inferred pressure and these independent wind models indicates that $\tau$ Boo b possesses a compressed but persistent magnetosphere. Within such a magnetosphere, corotation breakdown can drive an M-I current system capable of producing the observed radio power. This makes an auroral origin, driven by M-I coupling, a viable explanation for the tentatively detected emission \citep{2021A&A...645A..59T}. However, because $\tau$ Boo b is a slow, tidally-locked rotator, the rotation-driven power is intrinsically weak, so we cannot exclude a contribution from star–planet interaction \citep{2013A&A...552A.119S}, which we do not model. More broadly, this demonstrates that the framework extends to the hot-Jupiter regime, recovering a physically consistent magnetosphere from the observed radio power alone.

\section{Discussion \& Conclusion} \label{sec:conclusion}

\begin{figure}
\centering
\includegraphics[width=0.75\textwidth]{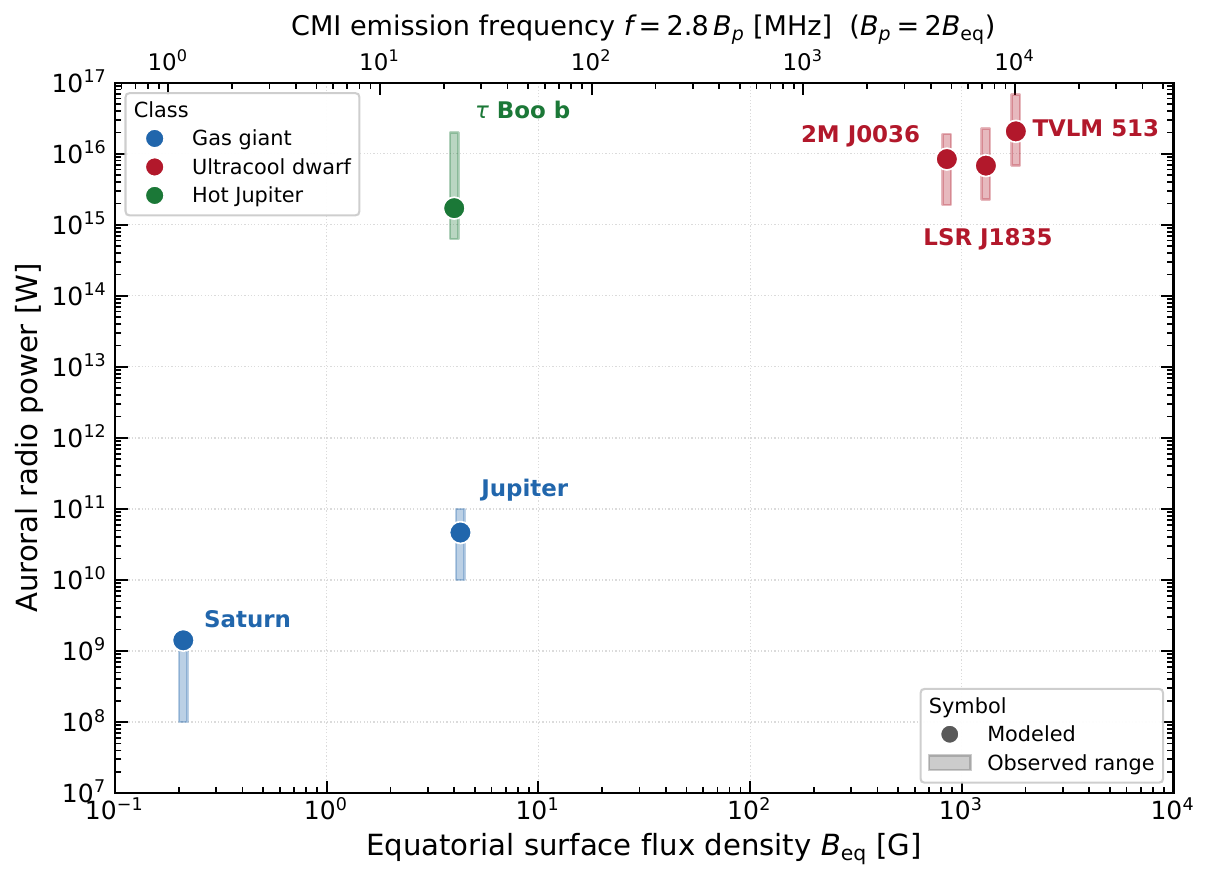}
\caption{Auroral radio power against equatorial surface magnetic flux density $B_{\rm eq}$ (lower axis), with the corresponding CMI emission frequency on the upper axis; both axes are logarithmic. Filled circles show our model result for each object, and the shaded vertical bars show the radio power range observed in previous studies, colored by class: gas giants (blue), ultracool dwarfs (red), and the hot Jupiter $\tau$ Boo b (green). Each model point uses the adopted parameters $(\Sigma_{\rm P}\,[\mathrm{mho}],\,\alpha\,[\mathrm{object\ radii}],\,n)$: Jupiter $(0.5, 30, 2.26)$, Saturn $(2.8, 20, 1.34)$, LSR J1835 $(21, 713, 2.26)$, TVLM 513 $(39, 713, 2.26)$, 2M J0036 $(116, 590, 2.26)$, and $\tau$ Boo b $(10^{5}, 9.3, 2.26)$, where $\tau$ Boo b's $\alpha$ is the midpoint of the range inferred in Section~\ref{sec:tauboo}. The points for LSR J1835 and TVLM 513 (both at $B_{\rm eq} = 1.5$ kG) are offset slightly along the horizontal axis for visibility.\label{fig:fig5}}
\end{figure}

Applied to gas giants, ultracool dwarfs, and a hot Jupiter, the model reproduces observed auroral radio powers (Figure~\ref{fig:fig5}), showing that a single shear-based framework spans these diverse systems. The model results (filled circles) fall within the ranges observed for each class (shaded bars), over four orders of magnitude in surface magnetic flux density and seven in radio power: the strong-field, fast-rotating ultracool dwarfs set the high-power end and the gas giants the low end, while $\tau$ Boo b reaches comparable power at low field through its high conductance. Extending it to a broader survey of gas-giant exoplanets is not yet straightforward because the model's input parameters (the plasma velocity profile, the Pedersen conductance, and the surface magnetic flux density) are unavailable for most targets. The cases we present, however, show how to fix these parameters without in situ measurement: the velocity gradient can be taken in the saturated regime ($n \gtrsim 2$), where the radio power is independent of $n$, so its exact value does not matter; the corotation-breakdown scale $\alpha$ is bounded above by the magnetopause standoff distance $R_{\rm mp}$, within which corotation must break down, setting the magnetospheric scale; and the conductance follows from the stellar-illuminated ionosphere through the \citet{2016MNRAS.461.2353N} conductance scaling.

Several idealizations limit the model's applicability. Axisymmetry reproduces the total auroral power but not the morphology of the emission; even Jupiter's aurora varies with local time, and for a tidally locked hot Jupiter \citep{2004A&A...425..753G} the permanent day-night contrast in stellar illumination and its subsequent ionospheric ionization breaks longitudinal symmetry, so our $\tau$ Boo b results are best read as azimuthally averaged. The dipole field is a similar first-order simplification; spacecraft in situ measurements have shown that Jupiter's magnetic field is significantly nondipolar \citep[e.g.,][]{2018GeoRL..45.2590C}. Moreover, our finding that $\alpha$ is approximately $R_{\rm mp}$ holds only in the saturated regime where the power is independent of $n$. Saturn, whose fitted gradient $n = 1.34$ lies below saturation, breaks down more gradually, so $\alpha$ is less cleanly tied to a single standoff distance; even so, its adopted $\alpha = 20\,R_{\rm S}$ is comparable to Saturn's observed magnetopause standoff ($\sim 22\text{--}27\,R_{\rm S}$ on average; \citealt{2008JGRA..11311209A}), so the identification remains consistent. At Jupiter, by contrast, corotation breaks down well inside the magnetopause ($\alpha = 30\,R_{\rm J}$ against an observed standoff of $\sim 60\text{--}90\,R_{\rm J}$; \citealt{2002JGRA..107.1309J}), so $R_{\rm mp}$ is in general an upper bound on $\alpha$, approached most closely by the compressed magnetospheres of fast rotators. 

Two further caveats bear on interpretation. First, the ionospheric conductance is the least constrained parameter, particularly for UCDs; here it is an input and cannot be derived from first principles. Second, CMI emission is strongly beamed, as observed for the solar system bodies \citep{1998JGR...10320159Z}; since the beam is not always directed at Earth, a target our model predicts to be bright enough for detection may still go undetected at a given epoch. Beaming geometry is the leading explanation for the non-detections that have followed tentative signals \citep{2023pre9.conf04048T,2024A&A...688A..66T}, so monitoring over a full rotation remains essential.

With these caveats, the framework is well suited to a broad parameter survey for exoplanets. Adopting a saturated gradient and $\alpha = R_{\rm mp}$, and estimating the surface magnetic flux density from a dynamo scaling law \citep{2009Natur.457..167C,2010A&A...522A..13R}, the model returns the range of auroral radio powers expected for a population of gas-giant exoplanets, providing a physically motivated target list for low-frequency facilities such as the Square Kilometre Array. More fundamentally, because the model maps the observed radio power onto a magnetospheric size through $\alpha = R_{\rm mp}$, a future detection would do more than confirm the presence of a magnetic field: it would indicate whether a planet sustains a magnetosphere and how large that magnetosphere is. Extending the model to terrestrial, potentially habitable worlds, where a magnetosphere governs atmospheric retention and shielding from stellar irradiation, is a natural next step.

For the cases we tested, the model reproduces a physically consistent magnetosphere from the observed radio power; for $\tau$ Boo b it also constrains the stellar-wind pressure at the planet's orbit, in agreement with independent MHD models (Section~\ref{sec:tauboo}), so it characterizes the planet's magnetosphere as well as its stellar-wind environment. By replacing the unobservable inputs of earlier coupling models with a single empirical velocity profile, the framework reduces the auroral radio power to a few physical parameters and inverts it into the size and state of a magnetosphere, across objects spanning orders of magnitude in magnetic flux density and rotation. Unlike the empirical radio-magnetic scaling law, which attributes the radio power to the incident stellar-wind power, our framework derives it from the planet's own magnetosphere-ionosphere coupling current, a physical model of the auroral current system rather than an empirical correlation, and returns the magnetospheric properties behind the emission. This compact formulation offers a foundation for more detailed modeling of exoplanetary magnetospheres.

\begin{acknowledgments}
 JDN was supported by STFC Grant UKRI1206. The generative AI tool Claude (Anthropic) was used, under the authors' supervision, for grammatical refinement of the manuscript drafted by the authors, and for logical consistency checking during revision. The authors take full responsibility for the scientific content, and all revisions were reviewed and verified by all co-authors. The code used in this work is available upon reasonable request to the corresponding author.
\end{acknowledgments}

\begin{contribution}
All authors contributed equally to this work.
\end{contribution}

\software{NumPy \citep{harris2020array}, SciPy \citep{2020SciPy-NMeth}, Matplotlib \citep{Hunter:2007}}



\bibliography{sample701}{}
\bibliographystyle{aasjournalv7}



\end{document}